\documentclass[fleqn,usenatbib]{mnras}

\usepackage{newtxtext,newtxmath}

\usepackage[T1]{fontenc}

\DeclareRobustCommand{\VAN}[3]{#2}
\let\VANthebibliography\thebibliography
\def\thebibliography{\DeclareRobustCommand{\VAN}[3]{##3}\VANthebibliography}

\usepackage{graphicx}	
\usepackage{amsmath}	
\usepackage{multirow}

\newcommand{\planck}[0]{\textit{Planck}}

\newcommand{\agora}[0]{\texttt{AGORA}}
\newcommand{\bahamas}[0]{\texttt{BAHAMAS}}

\title[kSZ constraints on $\tau$]{A persistent $\tau$ension? Constraints on the CMB optical depth with kSZ power spectrum and trispectrum limits and the Ly$\alpha$ forest}

\author[Thornton, Cain et al.]{
Joseph Thornton,$^{1}$\thanks{E-mail: jdt50@cam.ac.uk}
Christopher Cain,$^{2, 3, 4}$
Blake D. Sherwin,$^{1,2}$
Niall MacCrann,$^{1,2}$
\newauthor
Alexander Van Engelen,$^{4}$
and Srinivasan Raghunathan$^{5}$
\\
$^{1}$DAMTP, Centre for Mathematical Sciences, University of Cambridge, Wilberforce Road, Cambridge CB3 0WA, UK\\
$^{2}$Kavli Institute for Cosmology Cambridge, Madingley Road, Cambridge CB3 0HA, UK\\
$^{3}$Institute of Astronomy, University of Cambridge, Cambridge, CB3 0HA, UK\\
$^{4}$School of Earth and Space Exploration, Arizona State University, Tempe, AZ 85281, USA\\
$^{5}$Department of Physics \& Astronomy, University of California, Davis, Davis, CA 95616, USA
}

\date{Accepted XXX. Received YYY; in original form ZZZ}

\pubyear{\the\year{}}

\begin{document}
\label{firstpage}
\pagerange{\pageref{firstpage}--\pageref{lastpage}}
\maketitle

\begin{abstract}

The latest results from DESI, when combined with CMB data, provide a preference for evolving dark energy or a neutrino mass posterior that lies low relative to the expected minimum. It has been pointed out that these tensions within $\Lambda$CDM could be eased if the electron scattering optical depth to the CMB, $\tau_{\mathrm{CMB}}$, is $\sim 0.09$, several sigma above the latest low-$\ell$ EE polarization measurement from Planck. We investigate the consistency of this solution with other astrophysical and cosmological data sets: constraints on the endpoint of reionization from the Ly$\alpha$ forest, upper limits on the patchy kSZ power spectrum signal from ACT DR6, and limits on the trispectrum signal from SPT-3G. We aim to conservatively account for three challenges to any kSZ power spectrum analysis: (i) foreground modeling uncertainty, which we address by including a systematic error on the kSZ amplitude that spans the full range of simulated foreground models explored by ACT, so that our baseline is more permissive than any single model; (ii) the degeneracy of ``late-time’' kSZ from $z < 5$ with reionization signals, which we address by including only the minimal realistic amount of late-time kSZ when quoting upper limits, allowing the most room for reionization; and (iii) uncertainty in the reionization model, which we attempt to address by varying all relevant parameters in the AMBER reionization model with broad priors; some model dependence nonetheless remains. Our baseline analysis gives $\tau_{\mathrm{CMB}} < 0.0686$ at 95\% confidence, excluding $\tau_{\mathrm{CMB}} = 0.09$ at 99.9\% ($\approx 3.1\sigma$). Adding the SPT-3G trispectrum to our baseline gives $\tau_{\mathrm{CMB}} < 0.0663$ at 95\%, with a $> 99.9\%$ exclusion of $\tau_{\mathrm{CMB}} = 0.09$ ($\approx 3.4\sigma$). Our more realistic late-time kSZ model constrains $\tau_{\mathrm{CMB}} = 0.0503^{+0.0033(+0.0153)}_{-0.0098(-0.0111)}$ (posterior mean and 68\% (95\%) highest-density interval). Our results suggest either that a different explanation for the DESI-CMB tension is required, or that reionization is not fully described by the standard Pop II galaxy-driven reionization models as implemented in AMBER.

\end{abstract}



\section{Introduction}
\label{sec:intro}

New constraints on the expansion history of the universe from the Dark Energy Spectroscopic Instrument (DESI) have placed considerable strain on the concordance $\Lambda$CDM cosmology.
Within $\Lambda$CDM, the DESI DR2 BAO measurements are in $\sim2-3\sigma$ tension with CMB data, depending on the CMB dataset \citep{DESIDR22025, Planck2018, louisAtacamaCosmologyTelescope2025, calabreseAtacamaCosmologyTelescope2025, spt-3gcollaborationSPT3GD1CMB2026}. When supernova data is added to the DESI BAO and CMB data, $\Lambda$CDM is disfavored relative to an evolving dark energy ($w_0w_a$CDM) model at $\sim3-4\sigma$, depending on the supernova sample used \citep{DESIDR22025, popovicDarkEnergySurvey2026}.
In addition, limits on the summed neutrino masses from these data sets are in mild tension with lower bounds from terrestrial oscillation experiments~\citep{Loverde2024,Craig2024,Elbers2025a, greenCosmologicalPreferenceNegative2025}, again reflecting tensions between datasets within $\Lambda$CDM.   
The tensions can also be ameliorated in several other non-concordance models, including non-zero curvature~\citep{ChenZaldarriaga2025}.

One proposed resolution that preserves the concordance $\Lambda$CDM cosmology has been put forward by~\citet{sailerAddressingTensionsmathrmensuremathLambdamathrmCDM2026} and~\citet{Jhaveri2025}~\citep[see also][]{Allali2025,Sullivan2026}.  
These works suggested that if the electron scattering optical depth to the CMB is $\tau_{\rm CMB}\sim 0.09$, then agreement with neutrino oscillation experiments and $\Lambda$CDM can be restored to within $2\sigma$. 
This works by reducing the value of $\Omega_{\rm m}$ inferred by Planck, which allows the inferred neutrino mass from DESI to rise.
Historically constraints have been placed on $\tau_\mathrm{CMB}$ through \planck{} low-$\ell$ EE power spectrum measurements~\citep{Tristram2024, MonteroCamacho2026, Upadhyay2026}, with the `reionization bump' amplitude scaling as $\sim\tau_\mathrm{CMB}^2$ \citep{zaldarriagaPolarizationMicrowaveBackground1997}.
Current constraints from \planck{} measurements place this at $\tau_\mathrm{CMB}=0.0580\pm0.0062$ \citep{Tristram2024}, the uncertainty on which is $\sim 2-3$ times the cosmic variance limit of $\sigma(\tau_\mathrm{CMB})\approx0.002$.
The required $\tau_\mathrm{CMB}=0.09$ is, however, $\sim 5\sigma$ in tension with the \planck{} measurement, suggesting that invoking this solution would require re-examining the Planck low-$\ell$ EE likelihoods~\citep[e.g.][]{Tan2026}.
 However, it should be noted that a less extreme $\tau_\mathrm{CMB}=0.08$, while not completely removing the discrepancy, would reduce the tension to an acceptable level \citep{sailerAddressingTensionsmathrmensuremathLambdamathrmCDM2026}.
As such, we will also consider how strongly our results exclude $\tau_\mathrm{CMB}=0.08$.

In addition, it has been pointed out that a $\tau_{\rm CMB}$ this high may be in tension with cosmological and astrophysical data besides low-$\ell$ EE.  
\citet{cainCosmicMicrowaveBackground2025} showed that constraints on the reionization endpoint from the Ly$\alpha$ forest of high-redshift quasars~\citep[e.g.][]{Kulkarni2019,Keating2019,Nasir2020,Bosman2021,Zhu2024,Qin2024} combined with limits on the patchy kinematic Sunyaev–Zeldovich effect (pkSZ) power spectrum from the South Pole Telescope~\citep[SPT,][]{Reichardt2020} disfavour $\tau_{\rm CMB} \sim 0.09$ at $\gtrsim 2\sigma$.  
As pointed out by that work, the recent discovery that the tail end of reionization is being observed in the $5 < z < 6$ Ly$\alpha$ forest has transformed the forest from a lower limit on the reionization endpoint~\citep[e.g.][]{Fan2006} to a tight, two-sided constraint.
They showed that the Ly$\alpha$ forest and pkSZ power spectrum independently constrain the endpoint and duration of reionization respectively, together leaving little room for an early and/or extended reionization history that would produce a high $\tau_{\rm CMB}$.
A number of subsequent works have reached similar conclusions using a variety of astrophysical and cosmological data sets~\citep{Elbers2025b,Kageura2026,Garcia-Gallego2025,MonteroCamacho2026}. 

The finding that Ly$\alpha$ forest constraints on the reionization endpoint, combined with pkSZ power spectrum limits, rules out $\tau_{\rm CMB} = 0.09$ comes with several important caveats.  
The first is the possibility of an early phase of reionization driven by ``non-standard'' sources that leave a smaller imprint on the pkSZ than expected for ``standard'' sources (that is, Pop II galaxies).  
These could include Pop III stars~\citep{Park2013,Tan2025}, early sources with very hard ionizing spectra, such as very high-redshift AGN~\citep{Hegde2024}, Pop III XRBs~\citep{Sartorio2023}, or more exotic sources such as dark matter annihilation~\citep{Kaurov2016}.  
Such scenarios can have extended and/or non-monotonic reionization histories, and thus can preserve a late end to the bulk of reionization~\citep{Wang2026}.  
One such case study was recently explored by~\citet{Aggarwal2026} \citep[see also][]{Bansal2026}.  
Another caveat is that of modeling uncertainty {\it within} standard Pop II galaxy-driven reionization models.  
Several works have noted that the pkSZ signal depends not only on reionization's duration and midpoint, but also on the sizes and clustering of ionized bubbles, driven mainly by the spatial morphology of the sources~\citep[e.g.][]{Paul2021,jainProbingPhysicsReionization2024, Lopez2026}.
Finally, extracting the kSZ power spectrum from CMB data requires fitting for several highly uncertain extragalactic foregrounds, most of which are significantly larger than the desired signal \citep{raghunathanCrossinternalLinearCombination2023}.
Uncertainties in foreground modeling can lead to variations in the measured signal at the factor of $\sim 2$ level~\citep{beringueAtacamaCosmologyTelescope2025,Chaubal2026}.

This work considers the implications of recent constraints on the pkSZ signal from the Atacama Cosmology Telescope (ACT) DR6, presented recently in~\citet{louisAtacamaCosmologyTelescope2025}.  
Their current constraints on the total kSZ power at $\ell=3000$ are $D_{\ell=3000}^\mathrm{kSZ}=1.42^{+0.69}_{-1.00}\,\mu$K$^2$, which is lower than the one from~\citet{Reichardt2020} at $D_{\ell=3000}^\mathrm{kSZ}=3.0\pm1.0\,\mu$K$^2$.
Given the lower amplitude of the ACT results, one would expect to exclude $\tau_\mathrm{CMB}=0.09$ at higher significance compared to the \cite{Reichardt2020} derived constraints used in \cite{cainCosmicMicrowaveBackground2025}.
Indeed, the ACT limit was used to constrain the duration of reionization by \cite{beringueAtacamaCosmologyTelescope2025}, leading to a tighter limit than the \cite{Reichardt2020} measurement.
A central focus of our analysis is to robustly account for modeling uncertainty within standard reionization assumptions, and foreground uncertainty, as described above.
As an independent, complementary constraint, we also consider the kSZ trispectrum (4-point) limits from the South Pole Telescope (SPT) reported\footnote{See~\citet{maccrannAtacamaCosmologyTelescope2024} for corresponding trispectrum limits from ACT.} by~\citet{Raghunathan2024}, which primarily probes the reionization kSZ signal and is less sensitive to assumptions about the low-redshift kSZ \citep{smithDetectingPatchyReionization2017}. Because the two contributions are degenerate in the kSZ power spectrum, these assumptions can significantly affect reionization constraints derived from power spectrum measurements.
The goal of this work is to robustly quantify the implications of the ACT DR6 power spectrum \citep{louisAtacamaCosmologyTelescope2025, beringueAtacamaCosmologyTelescope2025}\footnote{We note that there have been updated power spectrum constraints from SPT in \cite{Chaubal2026}.} and SPT trispectrum limits \citep{Raghunathan2024} on the kSZ signal for $\tau_{\rm CMB}$, in combination with Ly$\alpha$ forest constraints on the reionization endpoint.

This work is organized as follows.  In \S\ref{sec:theory}, we review the theory of the kSZ signals and describe how we model each.  
\S\ref{sec:measurements} describes the measurements we use in our analysis, and \S\ref{sec:results} presents and discusses our main results.  
We conclude in \S\ref{sec:conc}.  
Throughout, we assume the following cosmological parameters: $\Omega_m = 0.3$, $\Omega_{\Lambda} = 1 - \Omega_m$, $\Omega_b = 0.045$, $h = 0.7$, $n_s = 0.96$ and\footnote{Note that the kSZ amplitude is dependent on cosmology.
In particular the strong ($\gtrsim\sigma_8^4$) scaling of the kSZ amplitude will mean our model will underestimate the kSZ by $\sim5\%-10\%$ relative to the~\citet{Planck2018} central value of $\sigma_8 = 0.82$.
This will only serve to make our results more conservative, and is significantly subdominant to the ACT posterior width on $D_{\ell=3000}^\mathrm{kSZ}$ ($\sim 0.1\sigma-0.2\sigma$).} $\sigma_8 = 0.8$, consistent with~\cite{Planck2018} results.
Distances are in co-moving units unless otherwise specified.

\section{Theory}\label{sec:theory}

\subsection{The inhomogeneous kinematic Sunyaev–Zeldovich effect}

The kSZ effect is the Doppler shift of CMB photons that scatter off free electrons moving with a bulk line-of-sight velocity $v_\mathrm{r}$.
The resulting temperature anisotropy is
\begin{equation}
\frac{\Delta T^\mathrm{kSZ}}{T_\mathrm{CMB}}(\hat{\mathbf{n}}) = -\int \mathrm{d}\chi\, g(\chi)\left[1+\delta_e(\chi\hat{\mathbf{n}})\right]v_\mathrm{r}(\chi\hat{\mathbf{n}}),
\label{eq:kSZlos}
\end{equation}
where $\chi$ is the comoving distance, $g=\dot{\tau}e^{-\tau}$ is the visibility function and $\delta_e$ is the free-electron overdensity.
After reionization $\delta_e$ traces the gas density, giving rise to the late-time (homogeneous) kSZ; during reionization it is mainly sourced by fluctuations in the ionized fraction, in the form of ionized bubbles, giving the early-time or patchy kSZ (pkSZ).
The velocity field is coherent on scales much larger than the ionized bubbles that dominate $\delta_e$, so to leading order the pkSZ power spectrum is given by \citep{maNonlinearKineticSunyaevZeldovich2002, smithDetectingPatchyReionization2017}
\begin{equation}
C_\ell^\mathrm{pkSZ}=\int\frac{\mathrm{d}\chi}{\chi^2}g^2(\chi)\langle v_\mathrm{r}(\chi)^2\rangle\,P_{ee}(k=\ell/\chi,z).
\label{eq:pkSZ2pt}
\end{equation}
The shape of $P_{ee}$, and hence $C_\ell^\mathrm{pkSZ}$, reflects the ionized bubble morphology \citep{gorceImprovedConstraintsReionisation2020}, while the amplitude grows with the duration (and to a lesser extent the redshift) of reionization.
A measurement of only the amplitude near $\ell\approx3000$ therefore mixes contributions from the timing, duration and morphology of reionization, and is additionally contaminated by late-time kSZ.

 Within the last decade, \citet{smithDetectingPatchyReionization2017, ferraroCharacterizingEpochReionization2018, alvarezMitigatingOpticalDepth2021} proposed the use of higher-order information to help disentangle these different effects that are degenerate in the kSZ power spectrum. They propose measuring the kSZ trispectrum, sourced by the modulation of the small-scale kSZ power spectrum by large-scale variations in the radial velocity squared, $v_r^2$. One defines a quantity $K(\mathbf{\hat{n}})$, which is the square of an observed CMB temperature map after high-pass filtering (e.g. to $\ell>3000$) to accentuate the kSZ.  $K(\mathbf{\hat{n}})$ is a measure of the local small-scale kSZ power spectrum. 
In the model of \citet{smithDetectingPatchyReionization2017} this small-scale power is modulated as 
\begin{equation}
    K(\mathbf{\hat{n}}) = \int \mathrm{d}z \frac{\mathrm{d}\bar{K}}{\rm{d}z} \eta(\mathbf{\hat{n}},z),
\end{equation}
where $\eta(\mathbf{\hat{n}},z)=v_r^2(\mathbf{\hat{n}},z)/\left<v_r(z)^2\right>$ and $\bar{K}$ is the sky-averaged $K(\mathbf{\hat{n}})$. This leads to a model for the power spectrum of $K$:
\begin{equation}
    C_L^{KK} = \int dz \frac{H(z)}{\chi(z)^2} \left(\frac{d\bar{K}}{dz}\right)^2 P_{\eta}^{\perp}\left(\frac{L}{\chi(z)}, z\right)
    \label{eq:pkSZ4pt}
\end{equation}
where $P_{\eta}^{\perp}\left(\frac{L}{\chi(z)}, z\right)$ is the power spectrum of $\eta$, evaluated at a wavenumber perpendicular to the line-of-sight.
Like $C_\ell^{\rm kSZ}$, $C_L^{KK}$ is sensitive to both the duration and time of reionization, but with a different degeneracy direction.
The $\left(\frac{d\bar{K}}{dz}\right)^2$ term in Equation~\ref{eq:pkSZ4pt} depends on the small-scale $C_\ell^{\rm kSZ}$ (since $\bar{K}$ is just $C_\ell^{\rm kSZ}$ integrated over some high-pass filter), and hence to some extent inherits the same sensitivity to $z_{\rm mid}$ and $\Delta z$.
However, a slower reionization (i.e. a broader $d\bar{K}/dz$) will also have a diluting effect on the non-Gaussianity producing the trispectrum - since the large-scale, line-of-sight velocity (squared) perturbations that generate the modulation will be projected over a longer line-of-sight distance.
$C_L^{KK}$ also has additional dependence on the timing and duration - its angular scale-dependence depends on $P_{\eta}^{\perp}\left(\frac{L}{\chi(z)}, z\right)$, which has a redshift-dependent turnover.
\citet{alvarezMitigatingOpticalDepth2021} demonstrate that the different sensitivities  that $C_L^{KK}$ and $C_\ell^\mathrm{pkSZ}$ have to reionization parameters results in degeneracy breaking in the $\Delta z - \tau$ plane, resulting in improved constraint on $\tau$, potentially comparable to cosmic-variance limited large-scale CMB polarisation observations, as targeted by next generation CMB satellite experiments.
Nonetheless, extragalactic foregrounds are likely to be extremely challenging for $C_L^{KK}$, since e.g. small residual CIB or tSZ may impart a trispectrum larger than the patchy kSZ signal \citep{maccrannAtacamaCosmologyTelescope2024,Raghunathan2024}.

\subsection{The Ly$\alpha$ Forest}
\label{subsec:lyaforest}

In recent years, it has become clear that the tail end of reionization is being observed in the spectra of high-redshift quasars.  
Early detections of transmission in the $z = 6$ Ly$\alpha$ forest~\citep[e.g.][]{Fan2006,McGreer2015} suggested that reionization must be at least mostly over by $z = 6$, setting the standard lower bound on the reionization endpoint.  
However, subsequent observations of the high-redshift forest revealed substantial sightline-to-sightline scatter, including some extended regions of complete absorption 10s-$100$s of Mpc in length~\citep{Becker2015,Bosman2018,Eilers2018,Bosman2021,Zhu2021}.  
After extensive investigation into the origin of these fluctuations~\citep{Chardin2015,DAloisio2015,Davies2016}, the community has largely converged on the conclusion that they are best explained by residual islands of neutral hydrogen~\citep{Kulkarni2019,Keating2019,Nasir2020}.  
These findings have been further strengthened by detections of damping wing signatures in the forest~\citep{Zhu2024,Spina2024}, and are supported by independent constraints on the $5 < z < 6$ ionizing photon mean free path~\citep{Becker2021,Zhu2023,Gaikwad2023}, the $z \sim 5.5$ IGM temperature~\citep{Gaikwad2020}, and higher-order Lyman-series absorption~\citep{Zhu2026,Hashemi2026}.  
Taken together, these probes paint a compelling picture that the last $10-20\%$ of reionization is being observed in the spectra of high-redshift quasars at $5 < z < 6$.  


These findings have key implications for inference on the timing of reionization using CMB data.  As pointed out by~\cite{cainCosmicMicrowaveBackground2025} (their Fig. 1), the Ly$\alpha$ forest has typically been interpreted as a {\it lower limit} on the reionization endpoint owing to the absence of Gunn-Peterson (GP) troughs at $z < 5$.  This condition still permits an early endpoint to reionization, which would allow for a short duration (low kSZ) and high midpoint (high optical depth).  However, requiring the endpoint of reionization to lie strictly within the $5 < z < 6$ range requires that a high midpoint be accompanied by a long duration\footnote{As also noted in~\citet{cainCosmicMicrowaveBackground2025}, the one-to-one association of midpoint with optical depth is (approximately) true only for symmetric reionization histories (see their Figure 2) - however, for asymmetric histories, $\tau$ also depends on $\Delta z$.  As we will see, the inclusion of the forest endpoint constraint thus imposes a tight relationship between duration and optical depth even in asymetric reionization histories. }.  This association is central to the main results of this work.

\subsection{Numerical Methods}
\subsubsection{AMBER} 

In this work, to model reionization observables, we use the Abundance Matching Box for the Epoch of Reionization (AMBER) from~\citet{tracAMBERSeminumericalAbundance2022,Chen2022}.  
AMBER uses 2nd order Lagrangian perturbation theory (2LPT) to compute the large-scale density and peculiar velocity fields, achieving few-percent-level agreement with N-body simulations.
Halo collapsed fractions in each cell down to a minimum halo mass $M_{\min}$ are computed using an Extended Press-Schechter scheme, and these are used to construct a reionization source field.  \
This source field is convolved with a radiation kernel with attenuation length $l_{\rm mfp}$ to estimate the radiation field.  Finally, this is ``abundance matched'' against some assumed reionization history (see below) to generate a realization of the reionization redshift field, from which the ionization field at any redshift can be computed.  
We refer the interested reader to~\cite{tracAMBERSeminumericalAbundance2022} for further details.

The reionization history in AMBER is parameterized using a modified Weibull function~\citep{Weibull1951}.  
It has three free parameters that describe the reionization history, given by
\begin{equation}
    z_\mathrm{mid} = z_{50};\quad \Delta z_{90} = z_{5} - z_{95};\quad A_z = \frac{z_5-z_{50}}{z_{50}-z_{95}},\label{eq:reionization_params_def}
\end{equation}
where $z_{\rm mid}$ is the midpoint of reionization, $\Delta z_{90}$ is the duration, and $A_z$ is the asymmetry parameter.  
These are expressed in terms of $z_5$, $z_{50}$, and $z_{95}$, which are the redshifts at which the global mass-weighted ionized fraction is $5\%$, $50\%$, and $95\%$.  
Note that the duration parameter in AMBER differs from the historically more common definition of duration, $\Delta z_{50} = z_{25} - z_{75}$ \citep[see e.g.][for discussion]{Raghunathan2024, beringueAtacamaCosmologyTelescope2025}.
These three parameters control the global reionization history, and the $M_{\rm min}$ and $l_{\rm mfp}$ parameters additionally modulate the topology of the ionization field.

In this work, we run AMBER in $1$ $h^{-1}$Gpc boxes with $1$ $h^{-1}$Mpc resolution elements --- half the box length and the same spatial resolution used in~\citet{Chen2022}.  
This is a factor of $2$ smaller than the minimum box length needed to fully converge on the kSZ power spectrum identified by~\cite{Chen2022}, and likely means our estimates are $5-10\%$ too low.  
This modest under-estimate is conservative in the context of our main results, as we will see later.  
We ran over $2,000$ AMBER simulations spanning a representative range of $z_{\rm mid}$, $\Delta z_{90}$, $A_z$, and $l_{\rm mfp}$, across the full prior ranges of Table~\ref{tab:priors} as needed for our main analysis (see \S\ref{sec:results} below for details).
We then linearly interpolate between these $2,000$ grid points when evaluating our likelihood (See \S\ref{sec:measurements}).
The outputs of the power spectrum and trispectrum vary slowly across our parameter space, so our interpolation is sufficient for this work\footnote{The development of a full emulator that can self-consistently incorporate changes to cosmology is beyond the scope of this paper and so is left to future work.  }.
We held the $M_{\rm min}$ parameter fixed to $10^8$ $h^{-1}M_{\odot}$ throughout our analysis, since~\cite{Chen2022} found that this parameter had little effect on the kSZ 2-point, and varying it would have substantially increased the computational cost of this study.

\subsubsection{Forward-modeling the kSZ and Ly$\alpha$ forest observations}
\label{subsubsec:reion_end}

The kSZ two-point is modeled using the Limber approximation, as described in~\citet{Chen2022} \citep[see also][]{Park2013, Lopez2026}.
We model the kSZ trispectrum by measuring the $KK$ power spectrum from the AMBER kSZ maps.
We produce the $K$ maps using the same procedure as \cite{maccrannAtacamaCosmologyTelescope2024} and \cite{kramerCrosscorrelatingPatchyScreening2025}.
We filter the AMBER maps using the same filters described in \cite{kramerCrosscorrelatingPatchyScreening2025} , and then reconstruct the $K$ map using a quadratic estimator with two copies of these filtered AMBER kSZ maps.
We use the same normalisation conventions as presented in \cite{maccrannAtacamaCosmologyTelescope2024} and direct the reader there for more details.

We implement the endpoint constraint from the Ly$\alpha$ forest in our analysis by requiring that the endpoint of reionization in our AMBER parameterization, $z_{\rm end} \equiv z_{95}$, lies in the interval $z_{\rm end} \in [5.3,6]$.  
The lower limit is motivated by the findings of~\citet{Bosman2021} that, at $z < 5.3$, the scatter in the Ly$\alpha$ forest is consistent with a highly ionized universe with a homogeneous UV background.  
The upper limit is motivated by the damping wing constraint from~\citet{Zhu2024} --- they found that their data could be best explained if the IGM is at least $6\%$ neutral at $z = 5.8$.  
We also note that several works have found, based on more comprehensive direct analyses of the Ly$\alpha$ forest mean transmission and/or large-scale fluctuations~\citep[e.g.][]{Gaikwad2023,Qin2024,Lopez2026b} that the endpoint must be within this redshift range to be consistent with forest observations.  
For simplicity, in this work, we do not attempt to use a Ly$\alpha$ forest likelihood built directly on any of the aforementioned constraints.  
Instead, we implement a simple step-function log-likelihood ($0$ for $5.3 < z_{95} < 6$ and $-\infty$ outside it) in our analysis.  
This approach broadly (and conservatively) captures the consensus that reionization ended somewhere within this range without tying us to a specific data set or likelihood.  
We have checked that a modest widening of this redshift range by $\Delta z = 0.25$ in both directions does not significantly affect our main results, which confirms that this approximate treatment is sufficient for our purposes.

\section{Measurements}
\label{sec:measurements}

\subsection{The kSZ power spectrum}
The kSZ power spectrum is inferred in the ACT model of \cite{louisAtacamaCosmologyTelescope2025} and \cite{beringueAtacamaCosmologyTelescope2025} through the decomposition of the multi-frequency TT, TE, and EE power spectra into different components.
The kSZ contribution to the TT power spectrum specifically, is constrained through an amplitude parameter $a_\mathrm{kSZ}$, applied to a kSZ template, $D_{\ell, 3000}^{\mathrm{kSZ}}$, derived from \cite{battagliaREIONIZATIONLARGESCALES2013}, with the template normalised to unity at $\ell=3000$.
As such $a_{\mathrm{kSZ}}=D_{\ell=3000}^\mathrm{kSZ}=\frac{\ell(\ell+1)}{2\pi}C_{\ell}^{\mathrm{kSZ}}|_{\ell=3000}$.
The other foregrounds are modeled with a range of amplitude, and spectral energy distribution (SED) parameters, with templates for the auto- and cross-spectra of each combination.
Beyond these, the ACT analysis also included additional shape parameters (e.g. $\alpha_\mathrm{tSZ}$) to extend beyond the standard template fitting, and found a favouring for non-zero values of $\alpha_\mathrm{tSZ}$.
The inferred $a_\mathrm{kSZ}$ posterior is thus sensitive to the specifics of the foreground modeling.
\cite{beringueAtacamaCosmologyTelescope2025} considers the effect of foreground modeling choices on these parameters, and provide a range of different final posteriors for $a_\mathrm{kSZ}$.
To include this foreground uncertainty in our analysis we both consider the individual $a_\mathrm{kSZ}$ posteriors for each foreground model\footnote{For the specifics of each foreground model we refer the reader to \cite{beringueAtacamaCosmologyTelescope2025}.
Throughout, we will use the same naming convention as presented therein.
} and the combined estimated systematic uncertainty as a whole.
We produce the latter $a_\mathrm{kSZ}$ posterior by taking the posterior of \cite{louisAtacamaCosmologyTelescope2025}, and convolving it with a split-normal distribution $\mathcal{SN}(0, 1.0, 0.2)$\footnote{The values denote $\mathcal{SN}(\mathrm{mode}, \sigma_+, \sigma_-)$}, given by the systematic error estimated in \citet{beringueAtacamaCosmologyTelescope2025}.
This error budget is estimated from foreground models that are preferred over the \cite{louisAtacamaCosmologyTelescope2025} baseline by $\geq 1\sigma$.
The systematic error is then taken as the largest shift in the central values of the preferred foreground model.
As such our convolved distribution is conservative, and encompasses the full range of individual foreground models.

The early- and late-time kSZ power spectra are expected to exhibit similar $\ell$-dependence \citep{Alvarez2016, Park2013}, and are only effectively constrained over a moderate range of scales, with the low-$\ell$ measurement dominated by primary CMB variance, and with high-$\ell$s limited by instrumental noise as well as other foreground contaminants.
For these reasons, \cite{louisAtacamaCosmologyTelescope2025} only modeled a single kSZ amplitude, however the amplitude parameter encapsulates the total kSZ power irrespective of sourcing epoch\footnote{This is not strictly true, as the shape of the kSZ 2-pt depends on $l_{\rm mfp}$ - however, most of the constraining power on $a_{\rm ksz}$ comes from near $\ell = 3000$ where the competing terms are at lowest amplitude, and as such the inferred amplitude is likely not too sensitive to the assumed shape anyway.  }, so only part of the measured amplitude will be from the patchy kSZ.
In our modeled amplitude we always include the contribution from the EoR, which we measure from the AMBER simulations, but we also include a contribution from the late-time kSZ through an additional additive amplitude $a_\mathrm{kSZ}^\mathrm{low-z}$.
For our baseline analysis we fix the value of $a_\mathrm{kSZ}^\mathrm{low-z}=0.89\mu$K$^2$, which is the contribution from the Ostriker-Vishniac (OV) effect for $z\le5$, as estimated in \cite{shawDECONSTRUCTINGKINETICSZ2012}.
This linear-theory signal provides an approximate lower bound on the post-reionization kSZ power at $\ell\sim 3000$, under the assumption that free electrons trace the matter distribution on linear scales, and that baryonic processes do not sufficiently deplete electrons on these scales.
As a lower bound on late-time kSZ this will produce a conservative upper limit on $\tau_\mathrm{CMB}$.
We explore other modeling choices for $a_\mathrm{kSZ}^\mathrm{low-z}$ in \S\ref{sec:extensions}, including setting its amplitude to zero.

We calculate a posterior distribution on $\tau_\mathrm{CMB}$ by sampling from the posterior distributions of reionization history parameters, $z_\mathrm{mid}, \Delta z_{90},$ and $A_z$ through the use of Markov Chain Monte Carlo (MCMC) sampling with the \texttt{emcee} package \citep{foreman-mackeyEmceeMCMCHammer2013}.
Our power spectrum likelihood ($\mathcal{L}_\mathrm{2pt}$) is simply taken as one of the aforementioned \cite{beringueAtacamaCosmologyTelescope2025} $a_{\mathrm{kSZ}}$ posteriors, $P(a_\mathrm{kSZ}(\Theta))$, which we evaluate at model parameters, $\Theta$.
As such, the likelihood is given (up to an additive constant) by
\begin{equation}
\ln\mathcal{L}_{\mathrm{2pt}}(\Theta) = \ln P(a_{\mathrm{kSZ}}=a_{\mathrm{kSZ}}^\mathrm{model}(\Theta)).\label{eq:lnli_twopoint}
\end{equation}
For the power spectrum, our model parameters include the AMBER parameters, and the optional low-redshift component amplitude, such that $\Theta\in\left\{z_{\mathrm{mid}}, \Delta z_{90}, A_{z}, l_\mathrm{mfp}, a_\mathrm{kSZ}^\mathrm{low-z} \right\}$.

For our baseline analysis we choose to be maximally conservative in $\tau_\mathrm{CMB}$ and so consider the systematic uncertainty convolved $a_\mathrm{kSZ}$ posterior, and OV-only late-time kSZ component.
We also include the Ly$\alpha$ forest information on the end of reionization in our baseline analysis.

Our uniform prior ranges are shown in Table~\ref{tab:priors}.
These priors were chosen such that the $\tau_\mathrm{CMB}$ prior is slowly varying and uninformative in the range of interest, and has significant support in the high-$\tau_\mathrm{CMB}$ range beyond $0.09$.
A discussion of priors and a comparison with different posteriors is given in Appendix~\ref{app:priors}.
\begin{table}
    \centering
    \begin{tabular}{c|c|c}
         \hline
         Type & Parameter & Prior \\
         \hline
         \multirow{4}{*}{AMBER} & $z_\mathrm{mid}$ & $\mathcal{U}(6.0, 16.0)$ \\
         & $\Delta z_{90}$ & $\mathcal{U}(1.5, 23.5)$ \\
         & $A_z$ & $\mathcal{U}(1.0, 9.0)$ \\
         & $l_\mathrm{mfp}$ & $\mathcal{U}(0.5, 5.0)$ \\
         \hline
         Late-time kSZ & $a_\mathrm{kSZ}^\mathrm{low-z}$ & $\mathcal{U}(0.89, 2.13)$\\
         \hline
         Trispectrum foreground & $A_\mathrm{fg-CMB}$ & $\mathcal{U}(0.0, 5.0)$ \\
    \end{tabular}
    \caption{Baseline priors used throughout this work.
    They have been chosen so that the prior on $\tau_\mathrm{CMB}$ has support at high-$\tau_\mathrm{CMB}$.
    This is ensured for both the case where the endpoint information is and is not included.
    In particular they produce a slowly varying prior between $0.05\lesssim \tau_\mathrm{CMB}\lesssim 0.11$ when the endpoint information is provided.
    The prior range on the $a_\mathrm{kSZ}^\mathrm{low-z}$ parameter is used when this parameter is free.
    At baseline it is fixed to $a_\mathrm{kSZ}^\mathrm{low-z}=0.89\mu$K$^2$ set by the OV effect.
    }
    \label{tab:priors}
\end{table}

\subsection{The kSZ trispectrum}\label{sec:trispectrum_method}
Current trispectrum measurements are dominated by foreground contamination (SPT-3G: \citealt{Raghunathan2024}; ACT DR6: \citealt{ maccrannAtacamaCosmologyTelescope2024}), so we expect its addition to our constraints to provide only small improvement.
As such, we only include a simple implementation of the trispectrum information to some of our analyses as a proof of concept, with a complete implementation left to future work.

We model the $C_L^{KK}$ explicitly from the same AMBER simulations used for our power spectrum analysis.
We follow the methodology of \cite{maccrannAtacamaCosmologyTelescope2024}, using the filters of \cite{kramerCrosscorrelatingPatchyScreening2025}.
Our modeled $C_L^{KK}$ will not have the same normalisation as the SPT measurement, so we rescale our outputs to match \cite{Raghunathan2024} at $\Delta z_{90}=4.0, z_\mathrm{mid}=8.0$, where their theory template is measured.
Finally, we follow \cite{Raghunathan2024} and apply an additional foreground contribution, $\tilde{C}_{L}^{K_\mathrm{F}K_\mathrm{F}}$, which is a measurement of the inferred $KK$ power spectrum from CMB lensing and foregrounds in the \agora{} simulation.
They find that variations in foreground modeling are well described by marginalization over an additional amplitude parameter on this template, so we adopt the same method here.
Our final model is thus
\begin{equation}
\hat{C}_{L, \mathrm{model}}^{KK}(\Theta_r, A_{\mathrm{fg-CMB}})= C_{L,\mathrm{AMBER}}^{KK}(\Theta_r) + A_{\mathrm{fg-CMB}}\tilde{C}_{L}^{K_{\mathrm{F}}K_{\mathrm{F}}},\label{eq:4point_model}
\end{equation}
where $\Theta_r$ are the AMBER parameters, and $A_\mathrm{fg-CMB}$ is the foreground amplitude.
As the trispectrum information will only provide a small contribution to the overall constraints, this approximate treatment of the overall normalisation is sufficient for a proof of concept.

Our final likelihood ($\mathcal{L}_\mathrm{4pt}$) is, up to some additive constant,
\begin{equation}
-2\ln\mathcal{L}_{\mathrm{4pt}}(\Theta) = \left(\hat{C}_{L, \mathrm{data}}^{KK}-\hat{C}_{L, \mathrm{model}}^{KK}(\Theta)\right)^\intercal \mathbb{C}^{-1}\left(\hat{C}_{L, \mathrm{data}}^{KK}-\hat{C}_{L, \mathrm{model}}^{KK}(\Theta)\right),\label{eq:lnli_fourpoint}
\end{equation}
where $\mathbb{C}$ is the covariance matrix provided by \cite{Raghunathan2024}, and we use the measured $C_{L, \mathrm{data}}^{KK}$ of \cite{Raghunathan2024}. 
As the area of the SPT-3G footprint used in their trispectrum measurement is only 100 square degrees, we neglect any covariance between it and the ACT kSZ power spectrum results, which were themselves measured over $19,000$ deg$^2$.
For the trispectrum measurements, our model parameters include the AMBER parameters, and the additional foreground amplitude, such that $\Theta\in\left\{z_{\mathrm{mid}}, \Delta z_{90}, A_{z}, l_{\rm mfp}, A_{\mathrm{fg-CMB}}\right\}$.

\section{Results and discussion}
\label{sec:results}
\begin{figure*}
    \centering
    \includegraphics[width=\linewidth]{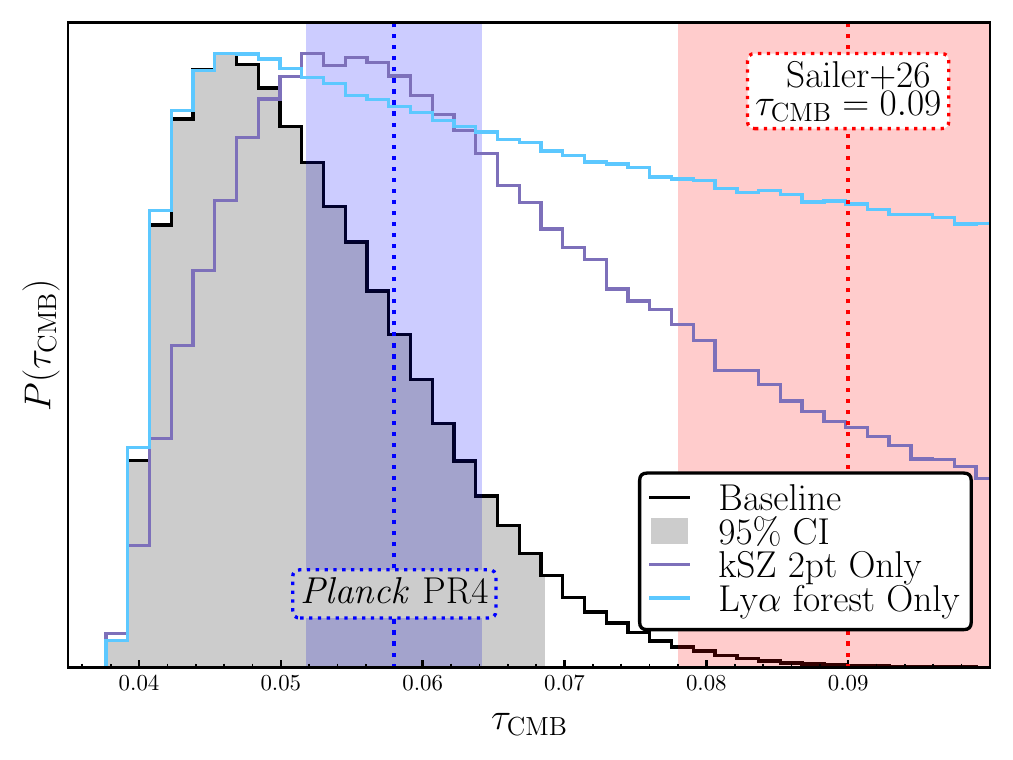}
    \caption{Posteriors on $\tau_\mathrm{CMB}$, normalised to the same maximum.
    Our baseline model with OV only late-time kSZ is shown in black, with the shaded grey region indicating the one-sided $95\%$ credible interval (CI).
    We also show the individual posteriors for the power spectrum alone in purple, and the end-point constraint provided by the Ly$\alpha$ forest in blue.
    The blue shaded region shows the $68\%$ CI from \protect\cite{Tristram2024}.
    The red shaded region shows the $68\%$ CI from \protect\cite{sailerAddressingTensionsmathrmensuremathLambdamathrmCDM2026} when $\tau_\mathrm{CMB}$ is inferred from the combined CMB, CMB lensing and BAO data without low-$\ell$ polarization data.
    We can see that our baseline highly disfavours the $\tau_\mathrm{CMB}=0.09$ scenario.
    }
    \label{fig:summary}
\end{figure*}

\subsection{Baseline Results}
\begin{figure*}
    \centering
    \includegraphics[width=\linewidth]{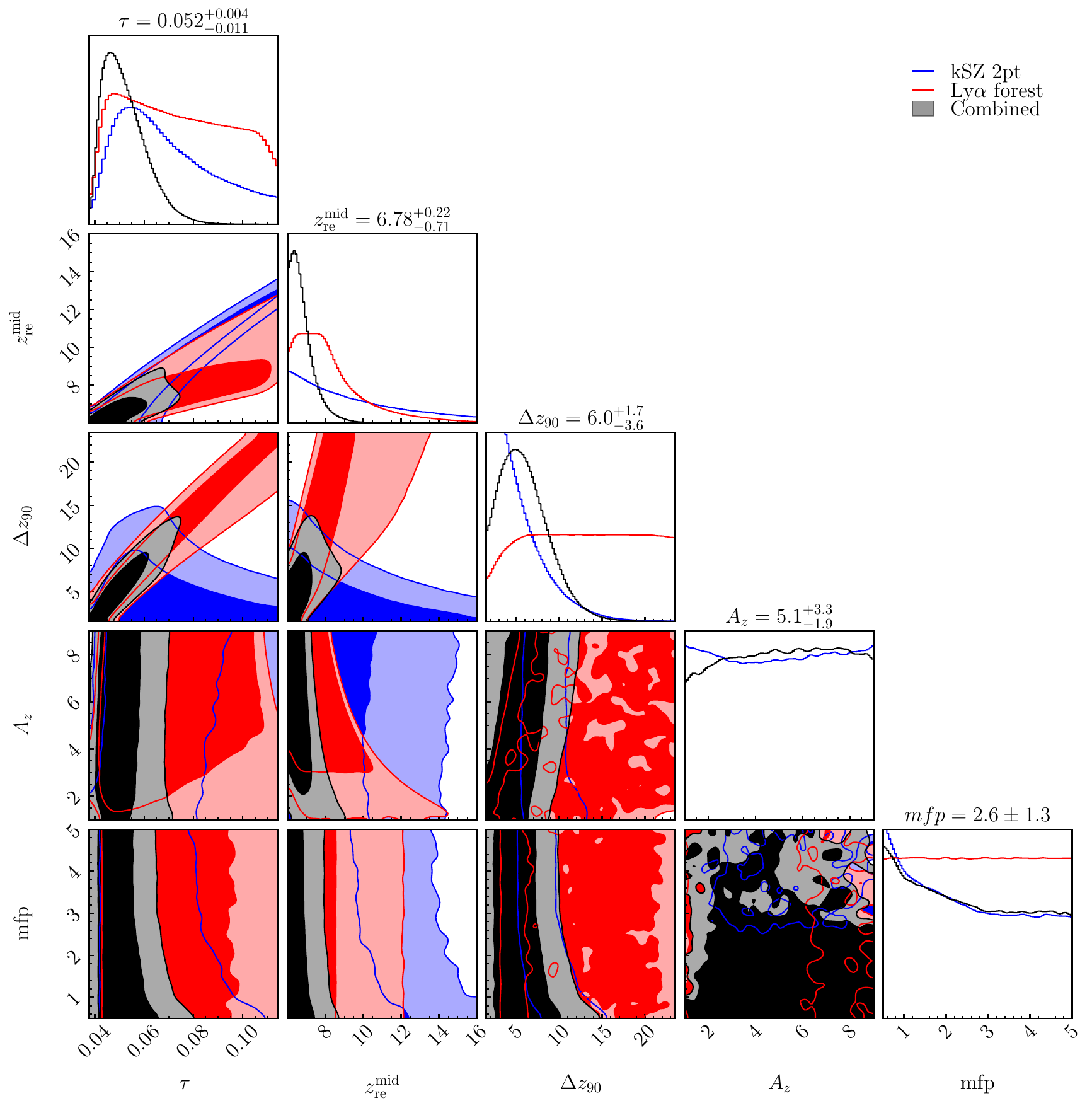}
    \caption{Contours of posteriors for the baseline analysis (black) along with the power spectrum only (2pt, blue) and Ly$\alpha$ forest only (red) constraints.
    The contours indicate the $68\%$ and $95\%$ regions.
    The overlapping of the individual component contours in this higher dimensional visualisation explains why the combination of Ly$\alpha$ forest information and power spectrum information produces a $\tau_\mathrm{CMB}$ posterior that peaks lower than either component separately.
    This is particularly visible in the $\Delta z_{90}$ and $z_\mathrm{re}^\mathrm{mid}$ panels.
    We can see that for all data combinations, $A_z$ and $l_\mathrm{mfp}$ (mfp) are poorly constrained by the data. 
    }
    \label{fig:corner}
\end{figure*}

A summary of the posterior distribution of $\tau_\mathrm{CMB}$ from our baseline analysis, as well as the individual kSZ power spectrum (2pt only in the figure) and Ly$\alpha$ forest based constraints by themselves, are shown in Figure~\ref{fig:summary}.
The baseline considers the ACT DR6 posteriors on $a_\mathrm{kSZ}$ from \cite{louisAtacamaCosmologyTelescope2025}, convolved with the systematic error estimate of \cite{beringueAtacamaCosmologyTelescope2025}, with a minimal late-time kSZ contribution from the OV effect, and tight two-sided constraints on the end-point of reionization provided by the Ly$\alpha$ forest.
Because the treatment of the trispectrum is only approximate (see \S\ref{sec:trispectrum_method}), we exclude it from our baseline analysis; see \S\ref{sec:trispectrum_results} for its inclusion.
We can see that even with the inclusion of a conservative systematic error budget we still strongly favour lower values of $\tau_\mathrm{CMB}$ than would be required to explain the observed tensions.
In fact we find that $\tau_\mathrm{CMB}=0.09$ is outside the $\approx99.9\%$ credible interval (approximately $3.1\sigma$), with a $\tau_\mathrm{CMB}<0.0686$ at $95\%$ confidence.
We can also see that individually both the kSZ power spectrum and Ly$\alpha$ forest information produce posteriors that peak well below $\tau_\mathrm{CMB}=0.09$.
Separately, neither well constrains the optical depth, as the Ly$\alpha$ forest only provides information about the end of reionization, whereas the kSZ power spectrum is sensitive to the duration.
As the optical depth depends mainly on the midpoint of reionization, the combination of duration and endpoint pins this down effectively.
A more detailed look at the constraints produced by each component in the $\tau_\mathrm{CMB}$ and AMBER parameter space is shown in Figure~\ref{fig:corner}.
The differing directions of degeneracy of the two probes is well demonstrated in the $\Delta z_{90}-z_\mathrm{re}^\mathrm{mid}$ panel of the corner plot.
Additionally the $\tau_\mathrm{CMB}$ panels show how the higher dimensional degeneracy breaking leads to the combined 1D $\tau_\mathrm{CMB}$ posterior peaks lower than either of the individual probes.

\subsection{Trispectrum results}\label{sec:trispectrum_results}
We also have the option of including additional information, in the form of the kSZ trispectrum.
We show this addition in the top left panel of Figure~\ref{fig:extensions}, and see only minor improvements to our baseline analysis.
In total the combination improves our constraints marginally to $\tau_\mathrm{CMB}=0.0514^{+0.0039}_{-0.0102}$.
We can see that the combination of the trispectrum and the Ly$\alpha$ forest information in the absence of power spectrum information does provide some constraining power, with an exclusion of $\tau_\mathrm{CMB}=0.09$ at 94.5\% confidence, however alone it is still far below the constraining power of the power spectrum information.
We note, however, that the current tripsectrum constraints are from just $\sim100\deg^2$ of SPT data. If foregrounds can be controlled over larger sky areas with deep data in upcoming or future datasets, the statistical power can rapidly improve (e.g. \citealt{alvarezMitigatingOpticalDepth2021}). Further degeneracy breaking may also be provided by kSZ$^2$ cross-correlation statistics with CMB lensing \citep{maccrann2026characterisingepochreionisationusing}, patchy screening \citep{kramerCrosscorrelatingPatchyScreening2025} or high-redshift galaxies \citep{La_Plante_2022}.
For a discussion on the constraining power of the trispectrum and power spectrum in relation to the $\tau_\mathrm{CMB}$ prior, see Appendix~\ref{app:priors}.

\subsection{Modeling and systematic uncertainty}\label{sec:extensions}
\begin{figure*}
    \centering
    \includegraphics[width=\linewidth]{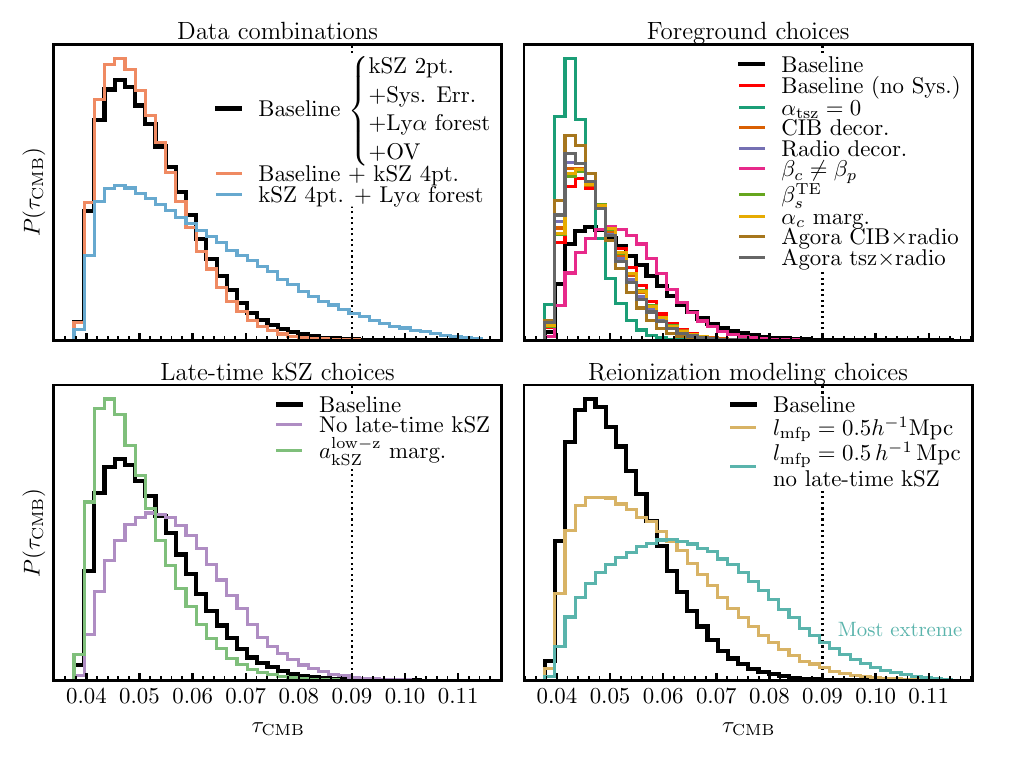}
    \caption{$\tau_\mathrm{CMB}$ posteriors for a range of different extensions to our baseline analysis, which contains by default the kSZ power spectrum of ACT DR6 in \protect\cite{louisAtacamaCosmologyTelescope2025}, convolved with the systematic error budget of \protect\cite{beringueAtacamaCosmologyTelescope2025}, in addition to a late-time kSZ component provided by the OV effect, and end-point information from the Ly$\alpha$ forest.
    All extensions are relative to the baseline analysis, which is shown in each panel as the black posterior.
    \textbf{Top left}: We show inclusion of addition information in the form of the kSZ trispectrum (4-point). We can see that it does not provide much additional constraining power to the baseline. The posterior for the 4-point alone is also shown, where it is clear that it does provide some constraining power by itself, but is subdominant to the power spectrum information.
    \textbf{Top right}: Here we show the selection of different foreground models tested, and we can see that all of them are well encompassed by the baseline model containing the additional systematic uncertainty. We refer the reader to \protect\cite{beringueAtacamaCosmologyTelescope2025} for a full breakdown of what each model refers to.
    We also include the baseline analysis without our default systematic uncertainty convolved (no sys.).
    This is simply the posterior from \protect\cite{louisAtacamaCosmologyTelescope2025}.
    \textbf{Bottom left}: Here we vary the treatment of the late-time kSZ component. Our baseline analysis has the minimal amount of late-time kSZ provided by linear theory alone (OV effect).
    We also show the extreme example of no late-time component, which also rules out $\tau_\mathrm{CMB}=0.09$ by more than $99\%$.
    Finally, a more realistic late-time component with a free amplitude parameter is shown.
    \textbf{Bottom right}:
    Here we consider stress tests to our model, by fixing the mean free path parameter in AMBER to the minimum of our baseline prior range.
    We show one version with our baseline late-time treatment (OV) and one with no late-time kSZ.
    Only in the latter case is $\tau_\mathrm{CMB}=0.09$ brought within the $95\%$ upper bound.
    }
    \label{fig:extensions}
\end{figure*}
Beyond our baseline and the addition of trispectrum information, we have three modeling uncertainties that we test here: the variation of our treatment of the low redshift kSZ component, the exploration of specific foreground modeling choices, and the effect of different AMBER parameters.
The results for each of these are shown in Figure~\ref{fig:extensions}.

A selection of the different foreground models of \cite{beringueAtacamaCosmologyTelescope2025} (without the additional systematic uncertainty) are shown in the top right panel of Figure~\ref{fig:extensions}.
All are well described by the overall baseline model, which includes the systematic uncertainty estimated in the aforementioned paper.
The most high-$\tau_\mathrm{CMB}$ permissive model corresponds to when the spectral indices of the clustering and Poisson parts of the cosmic infrared background are allowed to be different, named the $\beta_c \neq \beta_p$ model.
Even in this case, we find that both $\tau_\mathrm{CMB}=0.08$ and 0.09 are outside the $99.9\%$ credible interval ($\sim 3.6\sigma$ for 0.09).
Our baseline analysis is thus more conservative than any one specific model.
Similar conclusions were found for the $\Delta z$-only constraints in \cite{beringueAtacamaCosmologyTelescope2025}.
An additional concern could be the impact of unmodeled Carbon Monoxide (CO) lines that have been redshifted into CMB experiment frequency bands, causing biases to existing foreground model parameters.
In particular a potentially non-negligible CO$\times$CIB cross-spectrum can shift the radio and SZ parameters \citep{maniyarExtragalacticCOEmission2023,kokronContributionsExtragalacticCO2024, mehtaModelingLandscapeExtragalactic2026, zagattiExtragalacticCarbonmonoxideCO2026}.
We do not include their contributions here, but instead refer the reader to Appendix C of \cite{beringueAtacamaCosmologyTelescope2025} where it was shown that the addition of a CO$\times$CIB template produced subdominant shifts in $a_\mathrm{kSZ}$ posterior compared to our baseline uncertainty.
Additionally, all shifts from inclusion of CO$\times$CIB templates produced lower central values, which would result in even tighter bounds on the CMB optical depth, such that our current analysis is conservative.
A similar conclusion was found in \cite{mehtaModelingLandscapeExtragalactic2026}, where neglecting to model CO contributions was found to bias $a_\mathrm{kSZ}$ high, again implying that our standard analysis is conservative.

Our baseline analysis considers an assumed late-time kSZ component produced by only linear perturbations, and is thus a realistic minimum amount of late-time kSZ.
This was estimated by \cite{shawDECONSTRUCTINGKINETICSZ2012} to be $a_\mathrm{kSZ}^\mathrm{OV}=0.89\mu$K$^2$ in the interval $z\le5$.
As an alternative to this we also consider a more realistic late-time component from the \agora{} simulations.
From \agora{} we use the \bahamas{} 8.0 model as this has previously been found to be most consistent with the \cite{Reichardt2020} power spectrum measurements in combination with AMBER \citep{omoriAgoraMulticomponentSimulation2024}.
The \agora{} simulations only extend out to $z=3$, at which the amplitude is $D_{\ell=3000}^\mathrm{kSZ}=1.05\mu$K$^2$.
To extend this out to $z=5$, where AMBER stops, we add on the OV component between $3< z \le 5$ ($0.46\mu$K$^2$), producing an adjusted amplitude of $a_\mathrm{kSZ}^\mathrm{low-z}=1.51\mu$K$^2$.
To allow for some uncertainty in this amplitude, we allow $a_\mathrm{kSZ}^\mathrm{low-z}$ to vary,
with a flat prior on this parameter such that it is bounded by the OV effect on the low side, and has our adjusted \agora{} amplitude at its centre.
The exact prior is listed in Table~\ref{tab:priors}.
Both late-time models --- the fixed OV amplitude and the variable model --- are presented in the bottom left panel of Figure~\ref{fig:extensions}.
We quote the OV-only model as our conservative upper limit on $\tau_\mathrm{CMB}$, with $\tau_\mathrm{CMB}<0.0686$ at $95\%$ confidence, excluding $\tau_\mathrm{CMB} = 0.09$ at $99.9\%$ ($\approx 3.1\sigma$).
Our more realistic, variable late-time model yields a final posterior with $\tau_\mathrm{CMB}=0.0503^{+0.0033}_{-0.0098}$ \footnote{mean and $68\%$ highest posterior density region}, which strongly disfavours the high-$\tau_\mathrm{CMB}$ scenario, with a $\tau_\mathrm{CMB}<0.0651$ at $95\%$ confidence.
Finally for completeness we also consider a model with no late-time component.
This is then maximally permissive of the high-$\tau_\mathrm{CMB}$ scenario, but still leads to an upper bound of $\tau_\mathrm{CMB}<0.0757$ at $95\%$ confidence, ruling out $\tau_\mathrm{CMB}=0.09$ at the $99.50\%$ ($\approx 2.6\sigma$) level.
This scenario is also shown in the bottom left panel of Figure~\ref{fig:extensions}.

The mean free path parameter, $l_\mathrm{mfp}$, in AMBER sets the effective bubble size during the EoR.
As such, lower values of $l_\mathrm{mfp}$ adjust the shape of the kSZ power spectrum, which leads to moving its peak to smaller scales.
This in turn reduces the observed amplitude at $\ell=3000$.
As such the effect of a small $l_\mathrm{mfp}$ can be to hide the kSZ signal at smaller scales, allowing the same $a_\mathrm{kSZ}$ value to correspond to a higher $\tau_\mathrm{CMB}$ than would be naively assumed.
By default we marginalise over $l_\mathrm{mfp}\in[0.5, 5.0] h^{-1}$cMpc, however to allow for an extreme case of this effect we fix the value from the default $l_\mathrm{mfp}=3.0 h^{-1}$cMpc in AMBER to $l_\mathrm{mfp}=0.5 h^{-1}$cMpc.
As our baseline analysis is the most conservative in $\tau_\mathrm{CMB}$ posterior bounds, we apply this reduced $l_\mathrm{mfp}$ there.
This is shown in the bottom right panel of Figure~\ref{fig:extensions}.

Even in this scenario, we require the unrealistic removal of all late-time kSZ to bring the high-$\tau_\mathrm{CMB}$ exclusion below $2\sigma$, with an exclusion at $94.1\%$ ($\sim 1.6\sigma$).
This indicates that our results can either be interpreted as the exclusion of high-$\tau_\mathrm{CMB}$ scenarios if we assume standard reionization histories and IGM physics as described by the model space of AMBER, or that one must go outside this model space in one or more ways to allow the high-$\tau_\mathrm{CMB}$ case.
This extreme case is still brought back to $>2\sigma$ exclusion of $\tau_\mathrm{CMB}=0.09$ when we re-include the conservative late-time kSZ component.

A summary of all $\tau_\mathrm{CMB}$ constraints is given in Table~\ref{tab:tau_summary},
\begin{table*}
    \centering
    \begin{tabular}{c c c c c c c}
\hline
     Type & Name & Constraint & $95\%$ limit &$\tau_\mathrm{CMB}=0.08$ exclusion& $\tau_\mathrm{CMB}=0.09$ exclusion & Effective $\sigma$ (0.09)\\
     \hline
     \textbf{Baseline} & \textbf{OV} & $\mathbf{0.0523^{+0.0041}_{-0.0113}}$ & $\mathbf{0.0686}$ & $\mathbf{99.3\%}$ & $\mathbf{99.9\%}$ & $\mathbf{3.1\sigma}$\\
     \hline
     \multirow{2}{*}{Late-time} & Realistic & $0.0503^{+0.0033}_{-0.0098}$ & $0.0651$ & $99.7\%$ & $>99.9\%$ & $3.4\sigma$\\
      & No late-time & $0.0571^{+0.0064}_{-0.0132}$ & $0.0757$ & $97.4\%$ & $99.5\%$ & $2.6\sigma$\\
     \hline
     \multirow{8}{*}{Foregrounds} & $\alpha_\mathrm{tSZ}=0$ & $0.0445^{+0.0017}_{-0.0046}$ & $0.0519$ & $>99.9\%$ & $>99.9\%$ & $--$\\
      & $\alpha_c$ marg. & $0.0479^{+0.0028}_{-0.0074}$ & $0.0588$ & $>99.9\%$ & $>99.9\%$ & $4.9\sigma$\\
      & $\beta_c\ne \beta_p$ & $0.0529^{+0.0053}_{-0.0095}$ & $0.0664$ & $99.8\%$ & $>99.9\%$ & $3.6\sigma$\\
      & $\beta_s^\mathrm{TE}$ & $0.0479^{+0.0027}_{-0.0075}$ & $0.0590$ & $>99.9\%$ & $>99.9\%$ & $4.5\sigma$\\
      & CIB Decor. & $0.0478^{+0.0026}_{-0.0075}$ & $0.0591$ & $>99.9\%$ & $>99.9\%$ & $4.2\sigma$\\
      & Radio Decor. & $0.0475^{+0.0026}_{-0.0072}$ & $0.0585$ & $>99.9\%$ & $>99.9\%$ & $4.4\sigma$\\
      & Agora CIBxRadio & $0.0465^{+0.0023}_{-0.0063}$ & $0.0561$ & $>99.9\%$ & $>99.9\%$ & $--$\\
      & Agora tSZxRadio & $0.0473^{+0.0024}_{-0.0071}$ & $0.0580$ & $>99.9\%$ & $>99.9\%$ & $3.9\sigma$\\
     \hline
     \multirow{2}{*}{$l_\mathrm{mfp}=0.5 h^{-1}$cMpc} & OV & $0.0583^{+0.0060}_{-0.0169}$ & $0.0816$ & $93.9\%$ & $98.5\%$ & $2.2\sigma$\\
      & No late-time & $0.0656^{+0.0111}_{-0.0186}$ & $0.0914$ & $83.0\%$ & $94.1\%$ & $1.6\sigma$\\
     \hline
     Trispectrum & with Baseline & $0.0514^{+0.0039}_{-0.0102}$ & $0.0663$ & $99.7\%$ & $>99.9\%$ & $3.4\sigma$\\
     \hline
     \hline
     Trispectrum & without 2-point & $0.0612^{+0.0064}_{-0.0206}$ & $0.0909$ & $87.0\%$ & $94.5\%$ & $1.6\sigma$\\

    \end{tabular}
    \caption{Summary of $\tau_\mathrm{CMB}$ constraints for different modeling choices. Constraints are quoted as posterior mean and the $68\%$ highest posterior density interval.
    While the posteriors are highly non-Gaussian, the quoted $\sigma$ are given for intuition, calculated by the equivalent one-sided number of $\sigma$ corresponding to the equivalent percentage exclusion if the posteriors were Gaussian.
    They correspond to the exclusion of $\tau_\mathrm{CMB}=0.09$.
    The empty effective $\sigma$ rows indicate where our MCMC sampling produced no samples above $\tau_\mathrm{CMB}=0.09$.
    When considering the trispectrum we show two cases, one where the trispectrum information is included in addition to the baseline set up, and one where the trispectrum information is considered with only the endpoint information of the Ly$\alpha$ forest, i.e. without the power spectrum (2-point) information.}
    \label{tab:tau_summary}
\end{table*}
where we can see that both $\tau_\mathrm{CMB}=0.09$ and $\tau_\mathrm{CMB}=0.08$ are ruled out at more than $95\%$ confidence in all variations containing 2-point information, except the fixed, extremely short, mean free path models. 

\section{Conclusions}
\label{sec:conc}

It has been proposed that tensions between DESI BAO, \planck{}, and
terrestrial neutrino oscillation experiments within $\Lambda$CDM could be
relieved if the CMB optical depth is $\tau_{\rm CMB} \approx 0.09$, a result that is itself in tension with the \planck{} low-$\ell$ EE measurement.
In this paper we have tested whether such an optical depth can be realized and remain consistent with: the ACT DR6 constraints on
the kSZ power spectrum \citep{louisAtacamaCosmologyTelescope2025,
beringueAtacamaCosmologyTelescope2025}; the SPT kSZ trispectrum limits \citep{Raghunathan2024}, and Ly$\alpha$ forest constraints on the end of
reionization ($5.3 \le z_{\rm end} \le 6$).
We modeled the patchy kSZ signal for both the power spectrum and trispectrum, with the semi-numerical code AMBER, varying the midpoint, duration and asymmetry of the reionization history and the AMBER mean free path parameter.

Our baseline analysis used the ACT DR6 constraint on $a_\mathrm{kSZ}$, convolved with the estimated foreground systematic error of \citet{beringueAtacamaCosmologyTelescope2025}, in combination with information on the endpoint of reionization provided by the Ly$\alpha$ forest.
We chose to be maximally conservative, with only a linear-theory (OV effect) low-redshift kSZ contribution, and find that our baseline model produced a more high-$\tau_\mathrm{CMB}$ permissive posterior than any of the individual foreground models of \cite{beringueAtacamaCosmologyTelescope2025}.
We find $\tau_{\rm CMB} < 0.0686$ at $95\%$ confidence, and that $\tau_{\rm CMB} = 0.09$ lies outside the $99.9\%$ credible interval ($\approx 3.1\sigma$).
Adding the SPT-3G trispectrum to our baseline tightens the constraint only slightly, to $\tau_{\rm CMB} < 0.0663$ at $95\%$ confidence, while the inclusion of a more realistic low-redshift kSZ contribution strengthens the power spectrum only exclusion to $\tau_\mathrm{CMB}<0.0651$, with a final constraint of $\tau_\mathrm{CMB}=0.0503^{+0.0033}_{-0.0098}$.
We find that within AMBER, only an unrealistically low mean free path with negligible late-time kSZ power brings this value within $2\sigma$ of $\tau_\mathrm{CMB}=0.09$, while including a realistic late-time kSZ component restores an exclusion above $2\sigma$ even when the mean free path is very short.
While $\tau_\mathrm{CMB}=0.09$ has been suggested to fully alleviate existing tensions, a more moderate shift away from the \planck{} constraints would still help reduce the existing tension.
As such it is worth noting that our baseline analysis only excludes $\tau_\mathrm{CMB}=0.07$ at $96\%$ confidence, so a less extreme shift in $\tau_\mathrm{CMB}$ and a reduction in the overall tension is still permitted, even within our modeling framework.

These results show that monotonic, Pop~II-driven reionization histories that lie within the AMBER model space and are consistent with the Ly$\alpha$ forest have significant difficulty producing $\tau_{\rm CMB} \approx 0.09$ while satisfying current kSZ limits, in agreement with the findings of~\citet{cainCosmicMicrowaveBackground2025}.
Evading this conclusion requires at least one of three things to be true:
(i) one or more physical effects (from the ionizing source population and/or the IGM) that lie outside the model space of AMBER significantly impacts the derivation of $\tau_\mathrm{CMB}$ from the combination of kSZ and Ly$\alpha$ forest data;
(ii) there is some important feature missing from the ACT foreground analysis that, when accounted for, raises $a_{\rm kSZ}$; or
(iii) the DESI-CMB neutrino mass tension must be resolved by something other than high $\tau_{\rm CMB}$.  

\section*{Acknowledgements}

We thank Darby Kramer and Olga Garcia Gallego for helpful discussions.
Some calculations were run using computational resources distributed under NSF ACCESS allocation TG-PHY240332.
JT is supported by the University of Cambridge Harding Distinguished Postgraduate Scholars Programme.
CC acknowledges the Kavli Institute for Cosmology at Cambridge and the Beus Center for Cosmic Foundations at Arizona State University.
BDS is supported by the European Union (ERC, CosMicBacklight, 101229997).
NM is supported by a Royal Society University Research Fellowship.
AvE thanks the Kavli Institute for Cosmology Cambridge for their hospitality during his stay as a Kavli Medium-Term Visitor,  during which part of this work was performed.  AvE was supported by NASA grants 80NSSC24K0665, 80NSSC23K0747 and 80NSSC23K0464, and NSF AAG grant 588167. 
SR acknowledges support of Michael and Ester Vaida, and the National Science Foundation via award OPP-1852617. 





\bibliographystyle{mnras}
\bibliography{example} 




\appendix

\section{Priors}\label{app:priors}
Given that our model has a number of free parameters, it is important to verify that our results are not driven by prior volume or projection effects.

\begin{figure}
    \centering
    \includegraphics[width=\linewidth]{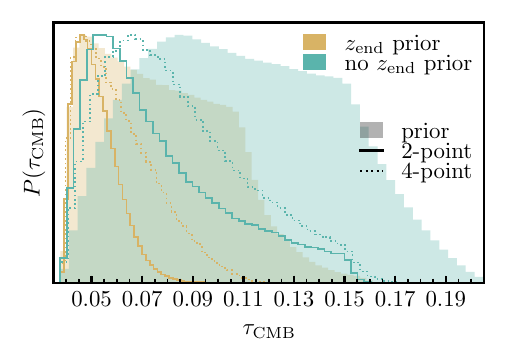}
    \caption{Posteriors on $\tau_\mathrm{CMB}$ given different data combinations, including the case in which no data is provided, and $\tau_\mathrm{CMB}$ is informed entirely by priors on the reionization history.
    We show the case where the derived prior on the end-point of reionization is included in orange, and when not included in teal.
    We can see that the 2-point constraints on $\tau_\mathrm{CMB}$ are not prior dominated, and in all cases the posteriors peak significantly below the tension relieving $\tau_\mathrm{CMB}=0.09$.
    }
    \label{fig:tau_priors}
\end{figure}

Our baseline samples uniformly from the model AMBER parameters, following Table~\ref{tab:priors}.
The range of the uniform priors was informed by a desire for significant support, in the absence of data, on higher-$\tau_\mathrm{CMB}$, and to be uninformative in the range of interest.
This is shown in Figure~\ref{fig:tau_priors}, where we can see that both with and without end-point information, we have broad support over a large range of optical depths.
The prior ranges quoted in Table~\ref{tab:priors} are before the addition of the end-point information.

We also show the individual constraining power of the power spectrum (2-point) and trispectrum (4-point) kSZ statistics both with and without the end-point information.
In all cases the posteriors peak well below $0.09$, even in the case where the end-point information is not added, so that higher values of $\tau_\mathrm{CMB}$ are allowed.
We can see that the lower end of the posteriors may be affected by the prior, however this would only tighten our upper bound and thus our current prior provides a conservative estimate.

The main conclusion is that the power spectrum constraints are not prior dominated.

\section{ACT $a_\mathrm{kSZ}$ priors}
One might be concerned about the validity of using the inferred $a_\mathrm{kSZ}$ posteriors of \cite{louisAtacamaCosmologyTelescope2025} given that ACT will have placed their own priors on the parameter that may not agree with our own priors on the AMBER reionization parameters.

We explore this here by considering how our treatment relates to a more complete treatment, where the AMBER parameters and patchy kSZ signal is folded into the full ACT foregrounds pipeline.

Consider the ACT posterior on $a_\mathrm{kSZ}$, $P(a_\mathrm{kSZ}|\mathrm{data})$, to be given by
\begin{equation}
    P(a_\mathrm{kSZ}|\mathrm{data}) = \int \mathrm{d}\Theta^\mathrm{FG}\mathcal{L}\left(\mathrm{data}|\Theta^\mathrm{FG}, a_\mathrm{kSZ}\right)\Pi\left(\Theta^\mathrm{FG},a_\mathrm{kSZ}\right),
\end{equation}
where $\mathcal{L}\left(\mathrm{data}|\Theta^\mathrm{FG}, a_\mathrm{kSZ}\right)$ is the ACT likelihood, and $\Pi\left(\Theta^\mathrm{FG}, a_\mathrm{kSZ}\right)$ are their priors on foreground parameters, $\Theta^\mathrm{FG}$.
The kSZ amplitude parameter, $a_\mathrm{kSZ}$, has been separated out for clarity.

What we wish to infer is instead $P(\tau_\mathrm{CMB}\left(\Theta^\mathrm{R}\right)|\mathrm{data})$, where $\Theta^R$ are the reionization parameters in question, with $\tau_\mathrm{CMB}=f(\Theta^R)$.

In a full treatment one would then infer the posterior on $\tau_\mathrm{CMB}$ as
\begin{equation}
    P(\tau_\mathrm{CMB}|\mathrm{data}) = f\left(\int \mathrm{d}\Theta^\mathrm{FG} \mathcal{L}(\mathrm{data}|\Theta^\mathrm{FG}, \Theta^R)\Pi(\Theta^\mathrm{FG}, \Theta^\mathrm{R})\right).
\end{equation}
Provided all of the kSZ power spectrum arises from reionization, then $a_\mathrm{kSZ}$ is entirely defined by, and is the only parameter dependent on $\Theta^R$.
Thus $\mathcal{L}(\mathrm{data}|\Theta^\mathrm{FG}, \Theta^R)=\mathcal{L}(\mathrm{data}|\Theta^\mathrm{FG}, a_\mathrm{kSZ})$.
The priors are each placed independently on each parameter, and as such $\Pi(\Theta^\mathrm{FG}, a_\mathrm{kSZ}) = \Pi(\Theta^\mathrm{FG})\Pi(a_\mathrm{kSZ})$ and $\Pi(\Theta^\mathrm{FG}, \Theta^R) = \Pi(\Theta^\mathrm{FG})\Pi(\Theta^R)$.
Which, given that the ACT priors on $a_\mathrm{kSZ}$ are flat, implies that
\begin{equation}
    P(\tau_\mathrm{CMB}|\mathrm{data}) = f\left(P(a_\mathrm{kSZ}|\mathrm{data}))\Pi(\Theta^\mathrm{R})\right).
\end{equation}
As we take our likelihood to be the ACT posterior on $a_\mathrm{kSZ}$, this is exactly the case we use, so we lose nothing by not considering the full treatment.
It is worth noting that this is only true provided the kSZ is only constrained by a single amplitude parameter, if the full shape of the kSZ power spectrum in AMBER were propagated into the ACT analysis this result would no longer hold.
In particular parameters such as AMBER's $l_\mathrm{mfp}$ parameter, would now become degenerate with other foreground components, through the change in shape of the kSZ power spectrum.


\bsp	
\label{lastpage}
\end{document}